\documentclass[conference]{IEEEtran}
\IEEEoverridecommandlockouts
\usepackage{cite}
\usepackage{amsmath,amssymb,amsfonts}
\usepackage{graphicx}
\usepackage{textcomp}
\usepackage{xcolor}
\usepackage{booktabs}
\usepackage{array}
\usepackage{float}
\usepackage{subcaption}
\usepackage{algorithm}
\usepackage{algorithmicx}
\usepackage{algpseudocode}
\usepackage{booktabs}
\usepackage{multirow}
\usepackage{graphicx}
\newtheorem{definition}{Definition}
\algrenewcommand{\algorithmicrequire}{\textbf{Input:}}
\algrenewcommand{\algorithmicensure}{\textbf{Output:}}
\def\BibTeX{{\rm B\kern-.05em{\sc i\kern-.025em b}\kern-.08em
    T\kern-.1667em\lower.7ex\hbox{E}\kern-.125emX}}
\begin{document}

\title{HIG: A Balanced Hierarchical IVF Index for Efficient Range-Filtered Vector Search\\

}
\author{
\IEEEauthorblockN{
Sangqi Zhang\textsuperscript{1},
Liwei Wang\textsuperscript{1,*},
Shuhao Zhang\textsuperscript{1},
Yujie Shu\textsuperscript{1},
Qing Xie\textsuperscript{2},
Zhiyong Peng\textsuperscript{1,*}
}

\IEEEauthorblockA{
\textsuperscript{1}\textit{School of Computer Science, Wuhan University},
Wuhan, China\\
\{zhangsangqi, liwei.wang, shuhaozhang, yujieshu, peng\}@whu.edu.cn
}

\IEEEauthorblockA{
\textsuperscript{2}\textit{Wuhan University of Technology},
Wuhan, China\\
felixxq@whut.edu.cn
}

\thanks{\textsuperscript{*}Corresponding authors.}
}
\maketitle
\vspace{-0.8em}
\begin{abstract}
Filtered vector search has become a fundamental capability in modern retrieval systems, as many applications need to combine semantic nearest-neighbor search with structured constraints. Applications such as online product search and RAG systems require vector indexes to serve metadata-filtered queries while incorporating incremental data. Existing hybrid indexes, however, cannot balance query performance and update throughput on such evolving workloads. To address this challenge, we propose HIG, a dynamically updatable index that augments a two-level IVF hierarchy with portal centroid graph refinement, enabling cross-partition routing repair under a fixed probing budget without vector-level graph maintenance. To quantify the query--update trade-off, we introduce the matched-recall Query--Update Geometric Mean (QUGM) as a unified metric for evaluating query–update efficiency. Experiments show that HIG achieves the highest trade-off across all three evaluated datasets, demonstrating the best overall balance between query and update performance.
\end{abstract}

\section{Introduction}
Advances in deep learning and approximate nearest-neighbor (ANN) search have enabled a wide range of retrieval applications, including product discovery, social-media search, multimedia retrieval, and retrieval-augmented generation (RAG)~\cite{street2shop,realtimevisualsearch,sir,realtimesocial,streamingrag}. These applications often combine vector similarity search with structured predicates, such as price ranges, timestamps, or document metadata, forming a task known as \emph{Range-Filtered ANN search (RF-ANN) }. 

\begin{figure*}[!t]
    \centering
    \includegraphics[width=0.9\linewidth]
    {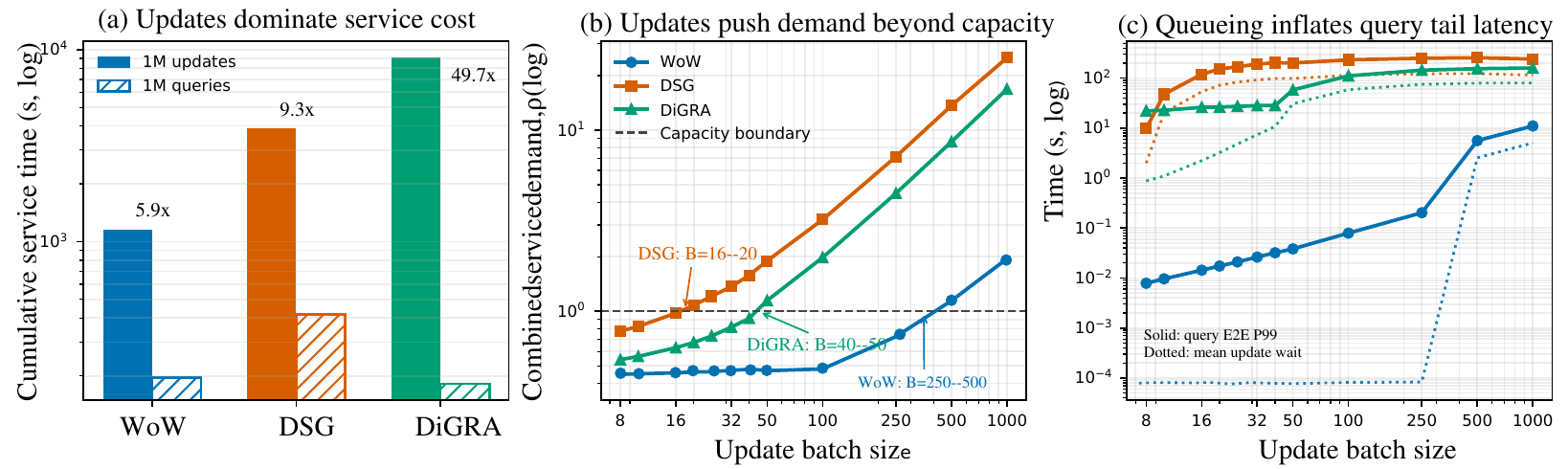}
\caption{
Preliminary evidence of update-induced system pressure in dynamic hybrid search.
(a) Update processing is substantially more expensive than query processing.
(b) After increasing the batch size, the system service demand exceeds the capacity boundary.
(c) Capacity overflow leads to update queuing, and amplifies the query end-to-end P99.}
\label{fig:pre}
\end{figure*}

Efficient RF-ANN search often relies on carefully organized index structures, such as proximity graphs and partitions. In order to maintain high retrieval performance, modern retrieval systems must accommodate incremental data, which requires index structures to support efficient queries and updates without frequent rebuilding. However, recent studies mostly focus on the query performance of the
indexes and pay few attention to the building and updating cost, which can incur substantial update overhead.  To illustrate this issue, we conduct a preliminary experiment on representative dynamic RF-ANN indexes, to analyze the time required for query processing and incremental insertion.

\textbf{Observation 1: The substantial time required for incremental index updates makes update efficiency an indispensable dimension of dynamic ANN performance. } 
Figure~\ref{fig:pre} provides preliminary evidence that index update is one of the major system costs in dynamic hybrid search. Under matched-recall at 0.95 settings, processing one vector update costs roughly \(6\times\) to \(50\times\) as much as processing one query across the evaluated methods (Figure~\ref{fig:pre}(a)).

\textbf{Observation 2: As update requests accumulate, processing the growing backlog can increasingly compete with query execution for system resources, thereby degrading overall query performance.} 
As the update batch size increases, the resulting service demand eventually exceeds the system's processing capacity (Figure~\ref{fig:pre}(b)). Once the update workload exceeds capacity, pending updates accumulate and end-to-end query tail latency rises from sub-second levels to seconds or even hundreds of seconds (Figure~\ref{fig:pre}(c)). Since the intrinsic query execution time remains small, this degradation is primarily caused by update-induced queueing. These results show that dynamic hybrid indexes must optimize not only query efficiency, but also update cost and the ability to sustain continuous update arrivals.

These observations reveal an inherent trade-off between query efficiency and update efficiency: improving one may come at the expense of the other. Therefore, dynamic ANN indexes should be designed and evaluated by jointly considering both dimensions rather than optimizing query performance in isolation. Index structures optimized for fast queries may require expensive updates to preserve their search effectiveness, whereas update-friendly structures may sacrifice query efficiency. This challenge is not unique to dynamic ANN indexing. Similar trade-offs have also been recognized in hybrid transactional and analytical processing (HTAP) systems. For example, HyBench introduces H-Score, motivated by the observation that evaluating only one aspect cannot adequately characterize overall system performance~\cite{zhang2024hybench}. This provides a useful precedent for jointly evaluating complementary performance objectives through a unified metric. Following this principle, we consider query throughput and update throughput jointly under matched-recall conditions and introduce a complementary metric, QUGM, to characterize the overall query--update performance of dynamic ANN indexes.

As Table \ref{tab:comparison} shows, existing hybrid search approaches do not adequately address these requirements. Graph-based methods, such as HNSW and its variants, achieve strong retrieval performance by exploiting neighborhood connectivity structures~\cite{hnsw,nsg,wow}. However, maintaining graph connectivity under frequent updates often incurs substantial reconstruction and synchronization overhead, limiting their practicality in incremental environments~\cite{unify,dsg,freshdiskann}. Moreover, supporting attribute filtering typically requires additional graph traversal mechanisms or auxiliary structures, further increasing maintenance costs~\cite{acorn,filtereddiskann}.
In contrast, inverted-index-based approaches, including IVF and its extensions, naturally provide better scalability and update flexibility~\cite{ivfadc,faiss,milvus}. Their partition-based organization is well suited for integrating filtering conditions and supporting parallel query execution. Nevertheless, existing IVF-based hybrid search methods still face inherent challenges among query effectiveness and accuracy. In particular, achieving high recall often requires probing a large number of partitions or maintaining additional indexing structures, which can significantly increase query latency~\cite{spann,gaussdbvector}. These limitations become even more pronounced in dynamic workloads where index structures must continuously evolve alongside incoming data.

Consequently, there remains a significant gap between the requirements of modern dynamic applications and the capabilities of existing hybrid search systems. An ideal solution should simultaneously provide efficient hybrid search and update-friendly index maintenance, while preserving high retrieval quality under incremental workloads. 

To this end, we propose HIG, a balanced hierarchical IVF index designed to achieve a favorable trade-off between query performance and update efficiency. The key idea is to improve query effectiveness while avoiding the high maintenance costs.  Specifically, HIG incorporates a two-level partition hierarchy with centroid-level graph-guided routing refinement to improve cluster selection quality within a fixed budget. To further facilitate dynamic updates, HIG adopts a decoupled scalar-vector list organization to support efficient incremental insertion and range-restricted candidate processing. Together, HIG improves query performance through centroid-level portal graph refinement while reducing update overhead by avoiding costly vector-level maintenance.

The contributions of this paper are summarized as follows.

\begin{itemize}
    \item 
\textbf{A balanced hierarchical indexing architecture.} We propose HIG, a balanced hierarchical IVF index that integrates two-level partitioning with centroid-level graph-guided routing refinement. By performing portal graph-guided refinement at the centroid level, HIG improves cluster selection quality without increasing the downstream search budget. This design enhances query effectiveness while avoiding the maintenance overhead of vector-level graph structures.

    \item 
\textbf{Update-friendly data organization.} We introduce a decoupled scalar-vector list organization that facilitates efficient incremental insertion and range-restricted candidate processing. By decoupling update-sensitive scalar information from vector data, this design reduces the overhead associated with dynamic updates and avoids costly graph reconstruction or maintenance at the vector level.
    \item 
\textbf{Trade-off evaluation perspective.} We characterize the fundamental trade-off between query performance and update efficiency in RF-ANN search. Beyond conventional query-centric evaluation, we introduce a complementary evaluation perspective that jointly considers query throughput and update throughput, providing a more comprehensive assessment of index performance under dynamic workloads. 

\end{itemize}

\section{Problem Definition}
\label{sec:problem}
In this section, we formalize dynamic RF-ANN search
and introduce the notation used throughout the paper.
Table~\ref{tab:notation} summarizes the key notation.
\label{sec:problem}
\begin{definition}[Approximate Nearest Neighbor (ANN) Search]
\label{def:ann}
Given a dataset $D\subseteq\mathbb{R}^d$, a query
$q\in\mathbb{R}^d$, and a target $k$, ANN search aims to
approximate the exact $k$ nearest neighbors:
\begin{equation}
\operatorname{NN}_k(q,D)
=
\underset{S\subseteq D,\ |S|=k}{\arg\min}
\sum_{v\in S}\|q-v\|_2^2.
\end{equation}
\end{definition}
\begin{table}[t]
\caption{Key Notation for HIG}
\label{tab:notation}
\centering
\footnotesize
\setlength{\tabcolsep}{3pt}
\renewcommand{\arraystretch}{1.1}
\begin{tabular}{@{}p{2.3cm}p{5.5cm}@{}}
\toprule
\textbf{Symbol} & \textbf{Description} \\
\midrule
$\pi_c(i),\Gamma(i)$ & Primary coarse owner and routing memberships of fine cluster $i$ \\
$R,\rho_m$ & Membership cap per fine cluster and secondary-membership distance ratio \\
$n_c,n_f,M$ & Selected coarse regions, fine-probing factor, and fine budget $M=\min\{m_f,n_cn_f\}$ \\
$\mathcal{J}(q),\mathcal{F}_{\mathrm{adm}}(q)$ & Selected coarse regions and the fine clusters they admit \\
$\mathcal{B}_M(q),\mathcal{S}(q)$ & Base top-$M$ route and final route after Portal \\
$L_i=(O_i,\Delta_i),\tau$ & Fine list with ordered main and delta segments; merge threshold \\
$G_f,\kappa,G_p$ & Fine-centroid graph, its degree cap, and its cross-coarse subgraph \\
$T[j,j'],n_s$ & Fine cluster of region $j'$ closest to $c_j^{(c)}$; number of Portal source regions \\
$B_p,\mathcal{P}$ & Portal proposal budget and proposal set \\
$B$ & Per-query exact-distance budget (\texttt{search\_k}) \\
$\sigma_i,N_i,l_{\max}$ & Vector sum and record count of fine list $i$; migration threshold \\
$I_c,I_r,I_g,\epsilon_g$ & Maintenance intervals and centroid drift threshold \\
$G_c,\tau_{G_c}$ & Coarse imbalance and its adaptive rebuild threshold \\
\bottomrule
\end{tabular}
\end{table}
\begin{definition}[Dynamic Range-Filtered Approximate Nearest Neighbor Search]
\label{def:dynamic_rfnn}
Let
\begin{equation}
D_t=\{(v_i,a_i)\}_{i=1}^{n_t}
\end{equation}
denote the active dataset at time $t$, where
$v_i\in\mathbb{R}^d$ is a vector and $a_i$ is its associated
scalar attribute. The dataset evolves through insertions,
deletions, and updates of vector--attribute pairs.

Given a query
\begin{equation}
Q_t=(q_v,[a_{\min},a_{\max}],k),
\label{eq:dynamic-query}
\end{equation}
where $q_v\in\mathbb{R}^d$ is the query vector,
$[a_{\min},a_{\max}]$ is the scalar range predicate, and
$k$ is the requested number of neighbors, dynamic
range-filtered nearest neighbor (RF-ANN) search aims to
retrieve the $k$ nearest active vectors satisfying the
range predicate.

Specifically, define the eligible vector set as
\begin{equation}
D_a^t =
\left\{
v_i \mid (v_i,a_i)\in D_t,\;
a_{\min}\leq a_i\leq a_{\max}
\right\}.
\label{eq:filtered-dataset}
\end{equation}
The objective is to return the $k$ vectors in $D_a^t$
with the smallest distances to $q_v$, or all eligible
vectors if $|D_a^t|<k$.
\end{definition}
\begin{definition}[Selectivity]
\label{def:selectivity}
The selectivity of a range predicate is the fraction of
active records satisfying the predicate. Lower selectivity
indicates a more restrictive predicate and a smaller
eligible set.

For a nonempty fine list $L_j=(O_j,\Delta_j)$, its range
selectivity is defined as
\begin{equation}
\mathrm{Sel}(L_j,[a,b]) =
\frac{
\left|\left\{
(v_i,a_i)\in L_j :
a\leq a_i\leq b
\right\}\right|
}{
|L_j|
}.
\label{eq:local-selectivity}
\end{equation}
Here, $|L_j|$ denotes the number of active records in the
list. This quantity measures the fraction of records in
a partition that satisfy a given range predicate.
\end{definition}

\section{Related Work}
\begin{table*}[t]
\centering
\caption{Design comparison of representative dynamic RF-ANN indexes.}
\label{tab:comparison}
\small
\renewcommand{\arraystretch}{1.05}
\setlength{\tabcolsep}{8pt}
\begin{tabular}{lcccccc}
\toprule
Property 
& UNIFY 
& DSG 
& DiGra 
& WoW 
& RangePQ
& HIG \\
\midrule
Index structure & Unified graph & Dynamic graph & Dynamic graph & Window graph & PQ range index & \textbf{Hier. IVF} \\
Filtering & Joint-filter & Range graph & Range graph & Range graph & Range quant & \textbf{Ordered list} \\
Update support & Incremental & Incremental & Insert/delete & Insert/delete & Insert/delete & \textbf{Insert/delete} \\
Memory & Very high & High & Medium & Medium & Low & \textbf{Low} \\
Scalability & Moderate & High & High & High & High & \textbf{High} \\
Update efficiency
& Medium
& Medium 
& Medium
& Medium
& High
& \textbf{High} \\
Query efficiency
& High
& High 
& High
& High
& Medium
& \textbf{High} \\
\bottomrule
\end{tabular}
\end{table*}

Table~\ref{tab:comparison} summarizes the design differences between HIG and representative dynamic hybrid-search indexes. 
We discuss these methods along two main lines: graph-based approaches, which rely on graph traversal or range-aware graph maintenance, and IVF-based approaches, which use partitioning and probing to reduce search and update cost.

\textbf{Graph based methods.}
Graph-based indexes connect vectors through neighborhood
relationships and perform ANN search via graph traversal.
For hybrid search, existing methods incorporate attribute
constraints into graph construction, traversal, or graph
organization.

One direction focuses on predicate-aware or range-specialized
graph search. ACORN~\cite{acorn} employs predicate-aware
neighborhood expansion to preserve connectivity among
qualifying vertices. SeRF~\cite{serf} associates graph edges
with attribute intervals to represent range-specific
connectivity, while iRangeGraph~\cite{irange} constructs
query-specific graphs by combining precomputed elemental
graphs. WinFilter~\cite{winfilter} organizes ANN indexes
using a $\beta$-Window Search Tree, and UNIFY~\cite{unify}
introduces the Segmented Inclusion Graph (SIG) to support
multiple filtering strategies. STABLE~\cite{stable}
further studies hybrid ANNS under heterogeneous feature
and attribute distributions.

Another direction focuses on dynamic graph maintenance.
DSG~\cite{dsg} combines a rectangle tree with a dynamic
segment graph to support incremental updates.
DIGRA~\cite{DiGra} employs dynamic multi-way-tree
organization and lazy weight-based updates, while
WoW~\cite{wow} maintains hierarchical window graphs
for incremental range-filtered search.

Despite their effectiveness, these methods rely on
point-level graph connectivity or range-specific graph
structures, whose maintenance and traversal can incur
substantial overhead under continuous updates and
selective filtering.

\textbf{Partition and quantization based methods.}
IVF-based indexes partition vectors into clusters and
probe selected inverted lists, offering compact storage
and efficient index maintenance. Classical techniques
such as PQ, IVFADC~\cite{pq}, IMI~\cite{imi}, OPQ~\cite{opq},
and Polysemous codes~\cite{polysemous} improve vector
compression and search efficiency. Systems including
Faiss~\cite{faissgpu} and ScaNN~\cite{scann} further
demonstrate the practicality of quantization-based ANN.

Recent studies extend partition-based search to hybrid
and dynamic workloads. CAPS~\cite{caps} combines
vector partitioning with an Attribute Frequency Tree
for attribute-aware filtering, while Puck~\cite{puck}
uses multi-level quantization to prune irrelevant
clusters and candidates. RangePQ~\cite{rangepq}
specifically addresses dynamic RF-ANN by
combining a shared PQ index with an attribute-ordered
tree that maps ranges to relevant coarse clusters.

Other works focus on dynamic IVF maintenance.
SPANN~\cite{spann} adopts hierarchical balanced
partitioning for large-scale ANN, while
SPFresh~\cite{spfresh} and UBIS~\cite{ubis} improve
incremental partition maintenance and streaming updates.
Ada-IVF~\cite{adaptiveivf} employs adaptive partition
selection and local re-clustering, whereas
RAIRS~\cite{rairs} optimizes redundant assignment
and inverted-list layout. CLIP~\cite{clip} further
improves conventional IVF search through inter-list
and intra-list pruning.

These studies demonstrate the effectiveness of
partition-based indexing, yet address partition
organization, attribute filtering, and dynamic
maintenance through different mechanisms. 

\section{Method}
\label{sec:method}
\begin{figure*}[t]
\centering
\includegraphics[width=0.7\linewidth]{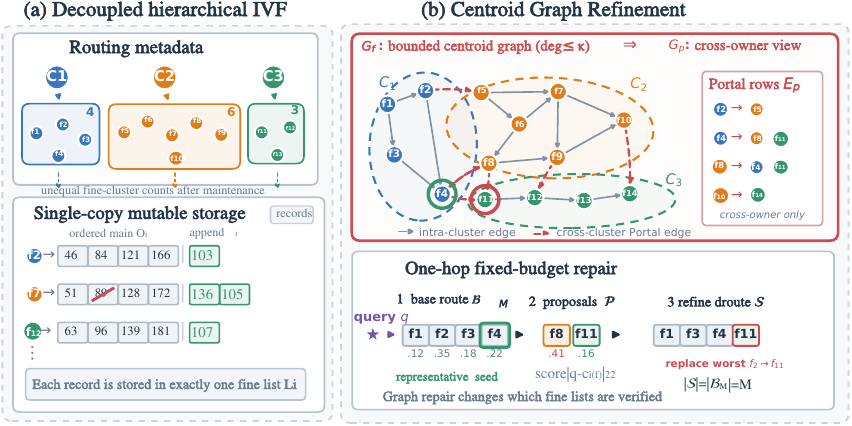}
\caption{Overview of HIG. A two-level IVF hierarchy produces a fixed-budget set of fine lists; Portal repairs coarse-boundary misses by replacing inferior lists in place; and segment-ordered lists together with budgeted cluster maintenance support dynamic updates.}
\label{fig:pipeline}
\end{figure*}
Figure~\ref{fig:pipeline} illustrates the overall architecture of HIG. In this section, we first introduce the hierarchical IVF structure of HIG and the Portal mechanism for refining cluster routing. We then describe how HIG organizes range-aware storage to support dynamic updates and how it processes RF-ANN queries. Specifically, HIG first identifies candidate fine clusters through hierarchical routing and then refines the selected clusters using portal graph under a fixed probing budget. To support insertions and deletions efficiently, HIG maintains scalar-ordered main lists and append-only delta segments, deferring costly list reorganization to later maintenance. Throughout the section, we explain how these components work together to balance query efficiency, memory overhead, and update performance.  For brevity, we write $q=q_v$, $a=a_{\min}$, and $b=a_{\max}$ when processing a query.
\subsection{Two-Level IVF Backbone}
\label{sec:index-build}

HIG first trains $m_f$ fine centroids
\begin{equation}
    \mathcal{C}^{(f)}=\{c^{(f)}_1,\ldots,c^{(f)}_{m_f}\}
\end{equation}
and assigns each record $(v,a)$ to its nearest fine centroid,
\begin{equation}
    \pi_f(v)=\arg\min_{i\in[m_f]}\|v-c^{(f)}_i\|_2^2.
\end{equation}
Each record is physically stored in only one fine list.  HIG then clusters the fine centroids into $m_c$ coarse centroids $\mathcal{C}^{(c)}$.  The primary coarse owner of fine centroid $i$ is
\begin{equation}
    \pi_c(i)=\arg\min_{j\in[m_c]}\|c^{(f)}_i-c^{(c)}_j\|_2^2.
\end{equation}
The coarse layer stores only centroids and routing maps, never records.  It therefore reduces routing cost without introducing another physical copy of the data.

A strict one-to-one fine-to-coarse map is sensitive to partition boundaries.  HIG therefore allows a fine centroid to be visible through a small number of nearby coarse regions.  Let $j_i^{(1)},j_i^{(2)},\ldots$ be the coarse regions sorted by increasing distance $\delta_i^{(r)}=\|c^{(f)}_i-c^{(c)}_{j_i^{(r)}}\|_2^2$, so that $j_i^{(1)}=\pi_c(i)$.  The routing memberships of fine cluster $i$ are
\begin{equation}
\begin{aligned}
    \Gamma(i)&=\{\pi_c(i)\}\cup\Gamma_{\mathrm{sec}}(i),\\
    \Gamma_{\mathrm{sec}}(i)&=\bigl\{j_i^{(r)} : 2\leq r\leq R,\;
    \delta_i^{(r)}\leq\rho_m^2\,\delta_i^{(1)}\bigr\}.
\end{aligned}
\label{eq:membership}
\end{equation}
Secondary regions are thus examined in distance order among the $R$ nearest coarse centroids, and a region is accepted only when it is nearly as close as the primary owner.  When several regions qualify, the closer ones are kept first, and $R$ caps the total.  We use $R=2$ and $\rho_m=1.05$, so each fine cluster has at most one secondary region.  When maintenance rebuilds the memberships, HIG keeps their total number at the value fixed at construction time; if more secondary memberships qualify, those with the smallest ratio $\delta_i^{(r)}/\delta_i^{(1)}$ are retained.  The visible fine set of coarse region $j$ is
\begin{equation}
    \mathcal{F}(j)=\{i\in[m_f]:j\in\Gamma(i)\}.
\end{equation}
This redundancy exists only in the routing metadata: the posting list and its records remain single-copy.  HIG thus decouples physical storage from routing visibility, widening boundary coverage without copying any record, while Portal supplies a more targeted repair when the selected coarse regions still exclude a useful fine cluster.

HIG also builds a directed graph $G_f=(\mathcal{C}^{(f)},E_f)$ over fine centroids, in which each node keeps at most $\kappa$ out-neighbors.  Instead of an exhaustive $O(m_f^2d)$ $k$NN computation, the row of fine cluster $i$ is selected from the candidate pool
\begin{equation}
    \mathcal{N}(i)=\mathcal{F}(\pi_c(i))\cup H\cup\bigcup_{j\in\mathcal{K}(\pi_c(i))}\mathcal{F}(j),
    \label{eq:graph-pool}
\end{equation}
where $\mathcal{K}(j)$ contains the $8$ coarse regions nearest to $c^{(c)}_j$, and the hub set $H$ collects, for every coarse region $j$, the $4$ clusters of $\mathcal{F}(j)$ closest to $c^{(c)}_j$.  The row keeps the $\kappa$ candidates closest to $c^{(f)}_i$.  Two slots are reserved: one for the closest candidate $u$ with $\pi_c(u)\neq\pi_c(i)$ (the reserved cross-region neighbor) and one for the closest hub; a reserved neighbor that is not already in the row replaces the last-ranked remaining entry.  Hence every fine cluster whose pool contains another region keeps at least one cross-region edge.  We use $\kappa=8$.  Each edge preserves a local neighborhood relation between two fine partitions.  Portal is interested in the subset of edges that cross primary coarse regions,
\begin{equation}
    G_p=(\mathcal{C}^{(f)},E_p),\quad
    E_p=\{(i,i')\in E_f:\pi_c(i)\neq\pi_c(i')\},
\end{equation}
rather than the complete graph.  $G_p$ is derived from $G_f$ by labeling each edge with the current primary owners of its endpoints, so it is refreshed whenever $G_f$ or $\pi_c$ changes (Section~\ref{sec:update-maintenance}).  These cross-region links describe where the hierarchical partition cuts through a local vector-space neighborhood and form the basis of Portal repair.

\subsection{Coarse-to-Fine Base Routing}
\label{sec:hier-graph-routing}

Given $Q=(q,[a,b],k)$, HIG first scores all coarse centroids by
\begin{equation}
    s^{(c)}_j(q)=\|q-c^{(c)}_j\|_2^2
\end{equation}
and selects the $n_c$ closest regions $\mathcal{J}(q)$.  Their routing memberships induce the admissible fine pool
\begin{equation}
    \mathcal{F}_{\mathrm{adm}}(q)=\bigcup_{j\in\mathcal{J}(q)}\mathcal{F}(j).
\end{equation}
Because a fine centroid may appear through several memberships, HIG deduplicates this union before scoring.  It then evaluates
\begin{equation}
    s^{(f)}_i(q)=\|q-c^{(f)}_i\|_2^2,
    \qquad i\in\mathcal{F}_{\mathrm{adm}}(q),
\end{equation}
and retains the globally best $\min\{M,m_{\mathrm{adm}}\}$ unique fine ids as the base route $\mathcal{B}_M(q)$, where $M=\min\{m_f,n_cn_f\}$ is the global fine-cluster budget and $m_{\mathrm{adm}}=|\mathcal{F}_{\mathrm{adm}}(q)|$. Here $n_f$ sets the average number of fine clusters per selected region, but the budget $M$ is shared across the selected coarse regions rather than divided into rigid per-region quotas. Consequently, a region can contribute more fine clusters when its centroids are closer to the query.

HIG keeps this routing stage, including Portal, purely geometric and applies the scalar predicate when records are verified inside the selected lists.  This division gives each signal a clear role: vector distance determines which partitions are promising, while the segment-ordered layout determines which records within those partitions satisfy the range condition.
\subsection{Portal Graph: Fixed-Budget Boundary Repair}
\label{sec:portal-routing}

Routing redundancy reduces, but cannot eliminate, coarse-boundary errors.  A fine cluster close to the query is still missed when its primary coarse region lies just outside $\mathcal{J}(q)$ and none of its secondary memberships points into $\mathcal{J}(q)$.  Portal repairs such misses at the centroid level, after base routing and before record verification.  It relies on two pieces of metadata.  The first is a coarse-pair portal table
\begin{equation}
    T[j,j']=\arg\min_{i:\,\pi_c(i)=j'}\bigl\|c^{(f)}_i-c^{(c)}_j\bigr\|_2^2,
    \qquad j\neq j',
    \label{eq:portal-table}
\end{equation}
which stores, for every source region $j$, the fine cluster of region $j'$ that lies closest to $j$.  The second is the cross-coarse graph $G_p$ defined in Section~\ref{sec:index-build}.  Secondary memberships are used only to form $\mathcal{F}_{\mathrm{adm}}(q)$; they are not a source of Portal proposals.

Portal takes the $n_s$ closest selected regions as sources and, for each source $j$, reads $T[j,d]$ for the two closest unselected regions $d$; an entry is empty, and skipped, when region $d$ owns no fine cluster.  A fine cluster is kept as a proposal only if it is not already admissible, i.e., $u\notin\mathcal{F}_{\mathrm{adm}}(q)$, so every proposal is a genuinely new cluster and never duplicates a base candidate.  The table alone can yield up to $2n_s=16$ proposals.  When fewer than $B_p$ table proposals survive this admissibility test, $G_p$ fills the remaining budget: the selected fine clusters are visited in route order, and their cross-region neighbors are proposed under the same test until $B_p$ proposals are collected.  At most $B_p$ proposals are scored per query, and proposals are never expanded, so Portal is a one-hop repair (Algorithm~\ref{alg:hig-search}).  We use $n_s=8$ and $B_p=16$.

Portal Graph examines the proposals in increasing $s^{(f)}_u(q)$ and replaces the last-ranked route entry $w$ only if $s^{(f)}_u(q)<s^{(f)}_w(q)$.  It exchanges entries but never appends them, and since proposals lie outside $\mathcal{F}_{\mathrm{adm}}(q)$, the entries of the final route $\mathcal{S}(q)$ stay distinct and satisfy
\begin{equation}
\begin{aligned}
|\mathcal{S}(q)| &= |\mathcal{B}_M(q)| \leq M,\\
\sum_{i\in\mathcal{S}(q)}s_i^{(f)}(q)
&\leq
\sum_{i\in\mathcal{B}_M(q)}s_i^{(f)}(q).
\end{aligned}
\label{eq:portal-monotone}
\end{equation}
Equation~\ref{eq:portal-monotone} guarantees that Portal never worsens the centroid-level routing objective while keeping the verification budget unchanged: it improves which fine lists are verified without increasing how many are passed to verification.
\subsection{Segment-Ordered Fine Lists}

Each physical fine list adopts a \emph{segment-ordered insertion-friendly layout} $L_i=(O_i,\Delta_i)$, where $O_i$ is sorted by attribute and $\Delta_i$ is an append-only insertion area.  New records are appended to $\Delta_i$ and become immediately searchable, so no insertion has to maintain a globally ordered list.

Within a selected list, two binary searches locate the qualifying slice $O_i[\ell,r)$ with $\ell=\mathrm{lower\_bound}(O_i,a)$ and $r=\mathrm{upper\_bound}(O_i,b)$.  $\Delta_i$ is divided in arrival order into blocks of several records, each storing the minimum and maximum attribute of its records; a query skips every block whose interval does not intersect $[a,b]$ and tests the remaining records individually.  The scalar predicate is thus applied before any exact distance computation.  HIG visits the selected lists in route order, computes exact distances for qualifying records until the distance budget $B$ (\texttt{search\_k}) is reached, and returns the $k$ nearest ones.  The budgets separate cleanly: $M$ bounds the lists, $B_p$ the Portal proposals, $B$ the exact distances, and $k$ the result size.

\begin{figure}[t]
\centering
\includegraphics[width=\linewidth]{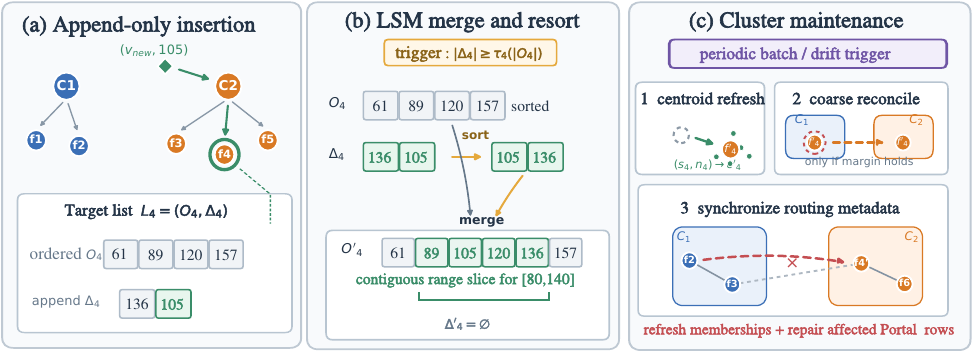}
\caption{Insertion workflow of HIG: append-only buffering, segment-ordered merging, and cluster maintenance.}
\label{fig:insert}
\end{figure}

Once $\Delta_i$ holds $\tau=256$ records, HIG sorts them by attribute and merges them into $O_i$ in one sequential pass; batched ingestion additionally flushes all insertion areas at batch boundaries (Figure~\ref{fig:insert} and Algorithm~\ref{alg:hig-insertion}).  A deletion inserts the record id into a global tombstone set in expected $O(1)$ time, and queries skip tombstoned ids.  An application-invoked compaction step later visits the lists in round-robin order, removes tombstoned records, subtracts them from $\sigma_i$ and $N_i$, and refreshes the attribute summaries.  Hence $\sigma_i$, $N_i$, and $|L_i|$ always describe the physically stored records ($N_i=|L_i|$), whereas the active size $n_t$ excludes tombstones; deletions alone never trigger maintenance.  Unlike graph-based methods, HIG handles deletion without modifying graph edges or compromising index connectivity, making deletion lightweight. Therefore, we focus primarily on insertion as the main update operation.

\begin{algorithm}[t]
\caption{HIG Insertion}
\label{alg:hig-insertion}
\begin{algorithmic}[1]
\Require Record $o=(\mathbf{x},a,\mathit{id})$; HIG index $\mathcal{I}$;
merge threshold $\tau$; maintenance intervals $I_c,I_r,I_g$;
drift threshold $\epsilon_g$
\Ensure Updated index $\mathcal{I}$
\State $i\gets\arg\min_{u\in[m_f]}\lVert\mathbf{x}-c^{(f)}_u\rVert_2^2$
\State Append $o$ to $\Delta_i$; update the vector sum and attribute
summaries of $L_i$
\Comment{immediately searchable}
\If{$|\Delta_i|\geq\tau$}
    \State $\Delta_i^{\mathrm{sorted}}\gets
        \Call{SortByAttribute}{\Delta_i}$
    \State $O_i\gets
        \Call{OrderedMerge}{O_i,\Delta_i^{\mathrm{sorted}}}$
    \State $\Delta_i\gets\emptyset$
\EndIf
\Statex \textit{Periodic maintenance, amortized over many insertions}
\State Every $5\times10^4$ insertions, refresh $c^{(f)}_u=\sigma_u/N_u$ for
lists whose statistics changed
\State Migrate up to $512$ far records from each of at most two lists with
$|L_u|>l_{\max}$
\Comment{fine-list migration}
\If{$I_c$ insertions since the last coarse check}
\Comment{coarse owner update}
    \State Soft-update $\mathcal{C}^{(c)}$; reassign $\pi_c(u)$ only under
    Eq.~\eqref{eq:owner-rule}
    \If{$I_r$ insertions since the last rebuild \textbf{and}
    ($G_c>\tau_{G_c}$ \textbf{or} $G_c$ doubled)}
        \State Rebuild $\mathcal{C}^{(c)}$, $\pi_c$, and $G_f$
        \Comment{global safeguard}
    \EndIf
    \If{some $\pi_c(u)$ changed}
        \State Refresh $\Gamma,\mathcal{F},T$; relabel $G_p$; repair the
        rows of moved clusters
    \EndIf
\EndIf
\If{$I_g$ insertions since the last graph update \textbf{and}
mean centroid shift $>\epsilon_g$}
\Comment{centroid-drift repair}
    \State $\mathcal{D}\gets$ clusters whose centroid moved by more than
    $\epsilon_g$ or whose owner changed
    \State Recompute the rows of $G_f$ for $\mathcal{D}$ and the rows
    pointing to $\mathcal{D}$; relabel $G_p$
    \Comment{full rebuild if widespread}
\EndIf
\State \Return $\mathcal{I}$
\end{algorithmic}
\end{algorithm}

\subsection{Budgeted Cluster and Metadata Maintenance}
\label{sec:update-maintenance}
HIG refreshes its hierarchy and routing metadata periodically, outside the foreground path, and limits each repair to the structures affected by the change.

\textit{Fine lists.}
An insertion updates only the statistics of its target list: the vector sum $\sigma_i$, the record count $N_i$, and the attribute summaries. Centroids are refreshed periodically as $c_i^{(f)}=\sigma_i/N_i$, without moving any stored record. Records move only when a list grows beyond a threshold $l_{\max}$, set to a few times the average list size. In that case, HIG migrates a bounded number of the records farthest from the list's centroid to closer neighboring lists and updates the statistics of both lists incrementally. $l_{\max}$ thus guides background draining rather than limiting insertions.

\textit{Coarse layer.}
Every $I_c$ insertions, the coarse centroids are softly moved toward the size-weighted means of their fine centroids. A fine cluster $i$ then moves from its owner $j$ to the closest region $j'$ only if the gain is significant in both absolute and relative terms:
\begin{equation}
\delta_i(j)-\delta_i(j')>\epsilon_a
\quad\text{and}\quad
\frac{\delta_i(j)-\delta_i(j')}{\delta_i(j)}\geq\epsilon_r,
\label{eq:owner-rule}
\end{equation}
where $\delta_i(j)=\lVert c_i^{(f)}-c_j^{(c)}\rVert_2^2$. These margins prevent fine clusters near region boundaries from oscillating between owners. As a global safeguard, HIG also monitors an imbalance score $G_c$ that combines coarse-region size variation with fine-centroid drift. When $G_c$ rises well above its recent level, HIG rebuilds the coarse layer with size-weighted $k$-means.

\textit{Routing metadata.}
An owner change refreshes $\Gamma$, $\mathcal{F}$, and $T$ and relabels the edges of $G_f$ to obtain $G_p$ in $O(m_f\kappa)$ time. Because the graph candidate pools depend on $\pi_c$, the rows of the moved clusters are repaired as well. Centroid drift is handled by the same mechanism: every $I_g$ insertions, if the mean centroid shift exceeds $\epsilon_g$, HIG recomputes the rows of the clusters that drifted by more than $\epsilon_g$ or changed owner, together with the rows pointing to them. The graph is rebuilt in full only when such changes are widespread. We use $I_c=2\times10^5$, $I_g=5\times10^5$, and $\epsilon_g=10^{-3}$.
\subsection{Complexity Analysis}
\label{sec:complexity-analysis}

Let $m_{\mathrm{adm}}=|\mathcal{F}_{\mathrm{adm}}(q)|$ and let $B$ denote the distance budget, which bounds the number of records reaching exact vector verification. A query scores the coarse centroids and the admissible fine centroids, selects the base route, gathers and scores at most $B_p$ Portal proposals, and then filters and verifies the selected lists. Its cost is
\begin{equation}
\begin{aligned}
O\Bigl(&m_cd+m_{\mathrm{adm}}(d+\log M)+M\kappa\\
&+B_p(d+\log B_p)+n_s\\
&+\textstyle\sum_{i\in\mathcal{S}}
\bigl(\log|O_i|+H_i+C_i\bigr)+Bd
\Bigr).
\end{aligned}
\label{eq:query-complexity}
\end{equation}
The term $m_{\mathrm{adm}}\log M$ accounts for top-$M$ selection, and $M\kappa$ bounds the out-neighbors inspected when Portal falls back to $G_p$; table proposals require $O(n_s)$ lookups. For each selected list, $\log|O_i|$ accounts for the two boundary searches in $O_i$, $H_i$ is the number of delta blocks whose summaries are checked, and $C_i$ is the number of delta records in overlapping blocks whose attributes are tested. Because $\Delta_i$ is merged as soon as it reaches $\tau$ records and summarized in blocks of 64, $H_i\leq\lceil\tau/64\rceil$ and $C_i<\tau$, so the unordered part adds at most $O(\tau)$ attribute checks per list. Because Portal replaces candidates within the same fine-list budget, it does not increase the number of lists passed to record verification.

An insertion costs $O(m_fd)$ to find its target list by scanning the fine centroids and $O(d)$ to append the record and update its local statistics. A merge sorts the $\tau$ buffered records in $O(\tau\log\tau)$ time and rewrites the list in one sequential pass of $O(d(|O_i|+\tau))$ time. Charging it to the $\tau$ insertions that filled $\Delta_i$ gives an amortized cost of
$O(\log\tau+d+d|O_i|/\tau)$ per insertion. Because $l_{\max}$ triggers migration but does not reject insertions, we state this bound in terms of the list size $|O_i|$ at merge time rather than assuming a strict upper bound of $l_{\max}$. Migration moves at most $2b_m$ records per insertion call, incurring an additional $O(b_md)$ cost if each moved record requires copying its vector. The batch-boundary flush merges each non-empty insertion area once per batch. If $r_i$ records are buffered in $\Delta_i$, its cost is bounded by
\[
O\left(
\sum_{i:\Delta_i\neq\emptyset}
\left[
r_i\log r_i+d(|O_i|+r_i)
\right]
\right).
\]
Periodic maintenance is charged separately. The coarse checks run once every $I_c$ or $I_g$ insertions, and their cost depends on the numbers of clusters rather than on the number of records: rebuilding the memberships and the Portal table takes $O(m_fm_cd)$, relabeling $G_p$ takes $O(m_f\kappa)$, and graph repair recomputes only the affected rows. Deletion takes expected $O(1)$ time before compaction.

The routing metadata require $O((m_f+m_c)d)$ space for the centroids, $O(Rm_f)$ for the routing memberships, $O(m_f\kappa)$ for $G_f$ and $G_p$, and $O(m_c^2)$ for the Portal table $T$. Unlike vector-level graph structures, these routing structures scale with the number of centroids rather than the number of indexed vectors.
\begin{algorithm}[t]
\caption{HIG Search Routing}
\label{alg:hig-search}
\begin{algorithmic}[1]
\Require Query $Q=(q,[a,b],k)$; centroids
$\mathcal{C}^{(c)},\mathcal{C}^{(f)}$; routing map $\mathcal{F}$;
primary owners $\pi_c$; portal table $T$; Portal graph $G_p$;
budgets $n_c$, $M$, $n_s$, $B_p$
\Ensure Selected fine clusters $\mathcal{S}$

\State $(j_1,\ldots,j_{n_c})\gets$ the $n_c$ coarse regions with
the smallest $s^{(c)}_j(q)$; $\mathcal{J}\gets\{j_1,\ldots,j_{n_c}\}$
\State $\mathcal{S}\gets$ the $\min\{M,m_{\mathrm{adm}}\}$ clusters of
$\mathcal{F}_{\mathrm{adm}}(q)$ with the smallest $s^{(f)}_i(q)$, in increasing order
\Comment{base route $\mathcal{B}_M(q)$}
\State $(d_1,d_2)\gets$ the two closest coarse regions not in
$\mathcal{J}$; $\mathcal{P}\gets\emptyset$
\For{$\ell=1,2$ \textbf{and} $r=1,\ldots,\min(n_s,n_c)$}
    \State \Call{Propose}{$T[j_r,d_\ell]$}
    \Comment{table proposals}
\EndFor
\For{each $i\in\mathcal{S}$ in route order, while $|\mathcal{P}|<B_p$}
\Comment{fallback to $G_p$}
    \For{each out-neighbor $u$ of $i$ in $G_p$, while $|\mathcal{P}|<B_p$}
        \State \Call{Propose}{$u$}
    \EndFor
\EndFor
\State Compute $s^{(f)}_u(q)$ for all $u\in\mathcal{P}$ and sort
$\mathcal{P}$ in increasing order
\Comment{$|\mathcal{P}|\leq B_p$ evaluations}
\For{each $u\in\mathcal{P}$ in this order}
    \State $w\gets$ last-ranked entry of $\mathcal{S}$
    \If{$s^{(f)}_u(q)\geq s^{(f)}_w(q)$}
        \State \textbf{break}
        \Comment{no later proposal can improve $\mathcal{S}$}
    \EndIf
    \State Replace $w$ by $u$ and restore the order of $\mathcal{S}$
\EndFor
\State \Return $\mathcal{S}$
\Statex
\Function{Propose}{$u$}
    \If{$u\neq\bot$ \textbf{and} $|\mathcal{P}|<B_p$ \textbf{and}
    $u\notin\mathcal{F}_{\mathrm{adm}}(q)\cup\mathcal{P}$}
    \Comment{$\bot$: empty table entry}
        \State $\mathcal{P}\gets\mathcal{P}\cup\{u\}$
    \EndIf
\EndFunction
\end{algorithmic}
\end{algorithm}
\section{Experiment}
\subsection{Experimental Setup}
\paragraph{Environment}
All experiments are conducted on a Linux server equipped with two Intel Xeon Gold 5218 CPUs (2.30 GHz), 64 hardware threads in total, 256 GB of system RAM, and CentOS 7.

\paragraph{Datasets.}
We evaluate HIG on three widely used ANN benchmark datasets
with different vector dimensionalities. Table~\ref{tab:datasets}
summarizes their statistics. Following prior studies on
range-filtered ANN search~\cite{wow,pmlr-v235-engels24a},
we use these benchmark datasets to evaluate query performance
under scalar range predicates. Specifically:

\begin{itemize}
    \item \textbf{SIFT1M}~\cite{jegou2011product}:
    contains one million 128-dimensional SIFT descriptors
    extracted from local image patches. It is a standard
    benchmark for evaluating ANN search performance.

    \item \textbf{GIST1M}~\cite{jegou2011product}:
    contains one million 960-dimensional GIST descriptors
    that capture the global visual structure of images.

    \item \textbf{DEEP10M}~\cite{babenko2016efficient}:
    consists of the first 10 million 96-dimensional feature
    vectors extracted from the last fully connected layer
    of GoogLeNet. It is widely used as a large-scale benchmark
for evaluating ANN search methods.
\end{itemize}

Since these benchmark datasets do not provide application-level
scalar attributes for our evaluation, we associate each vector
with an independently generated integer attribute sampled
uniformly at random. This follows the synthetic-attribute
construction commonly adopted in prior RF-ANN studies
~\cite{wow,pmlr-v235-engels24a}, allowing us to systematically
evaluate range filtering under different selectivity settings.
\paragraph{Metrics}
\begin{itemize}
    \item \textbf{Recall@k:} The fraction of ground-truth top-k neighbors returned after applying the scalar predicate.
    \item \textbf{QPS:} The number of queries divided by query time.
    \item \textbf{Update throughput:} The number of foreground inserted/deleted records divided by insertion time, denoted $\mathrm{InsertThroughput}$ in formulas.
    \item \textbf{Peak memory:} The maximum resident set size reported during the experiment.
    \item \textbf{Index size:} The final serialized index footprint.
\item \textbf{Query--Update Trade-off:}

Dynamic ANN indexes need to balance query efficiency and
incremental update efficiency. While QPS measures the
query processing capability, Update Throughput captures
the efficiency of inserting newly arriving data.
Optimizing either dimension alone may overlook the cost
incurred in the other. Therefore, we evaluate these two
dimensions jointly under matched-recall conditions.
We further report the
Query--Update Geometric Mean (QUGM):
\begin{equation}
\label{eq:qugm}
\mathrm{QUGM}
=
\sqrt{
\mathrm{QPS}\cdot\mathrm{InsertThroughput}
}.
\end{equation}
The geometric mean provides a symmetric aggregation
of the relative performance of the two dimensions.
Specifically, taking logarithms gives
\[
\log(\mathrm{QUGM})
=
\frac{1}{2}\log(\mathrm{QPS})
+
\frac{1}{2}\log(\mathrm{InsertThroughput}).
\]
Thus, equal relative improvements in query throughput
and update throughput contribute equally to the
overall metric. Unlike an arithmetic sum, the geometric
mean also penalizes an imbalance in which one dimension
is substantially weaker than the other.
\end{itemize}

\begin{table}[!t]
\centering
\caption{Statistics of the evaluation datasets.}
\label{tab:datasets}
\small
\setlength{\tabcolsep}{5pt}
\renewcommand{\arraystretch}{1.12}
\begin{tabular*}{\columnwidth}{@{\extracolsep{\fill}}lccc@{}}
\toprule
\textbf{Dataset} & \textbf{\#Vectors} & \textbf{Dimension} & \textbf{Source} \\
\midrule
SIFT  & 1M  & 128 & Image descriptors\\
GIST  & 1M  & 960 & Image descriptors\\
DEEP  & 10M & 96  & Visual features \\
\bottomrule
\end{tabular*}
\end{table}
\begin{figure*}[t]
\centering
\includegraphics[width=\linewidth]{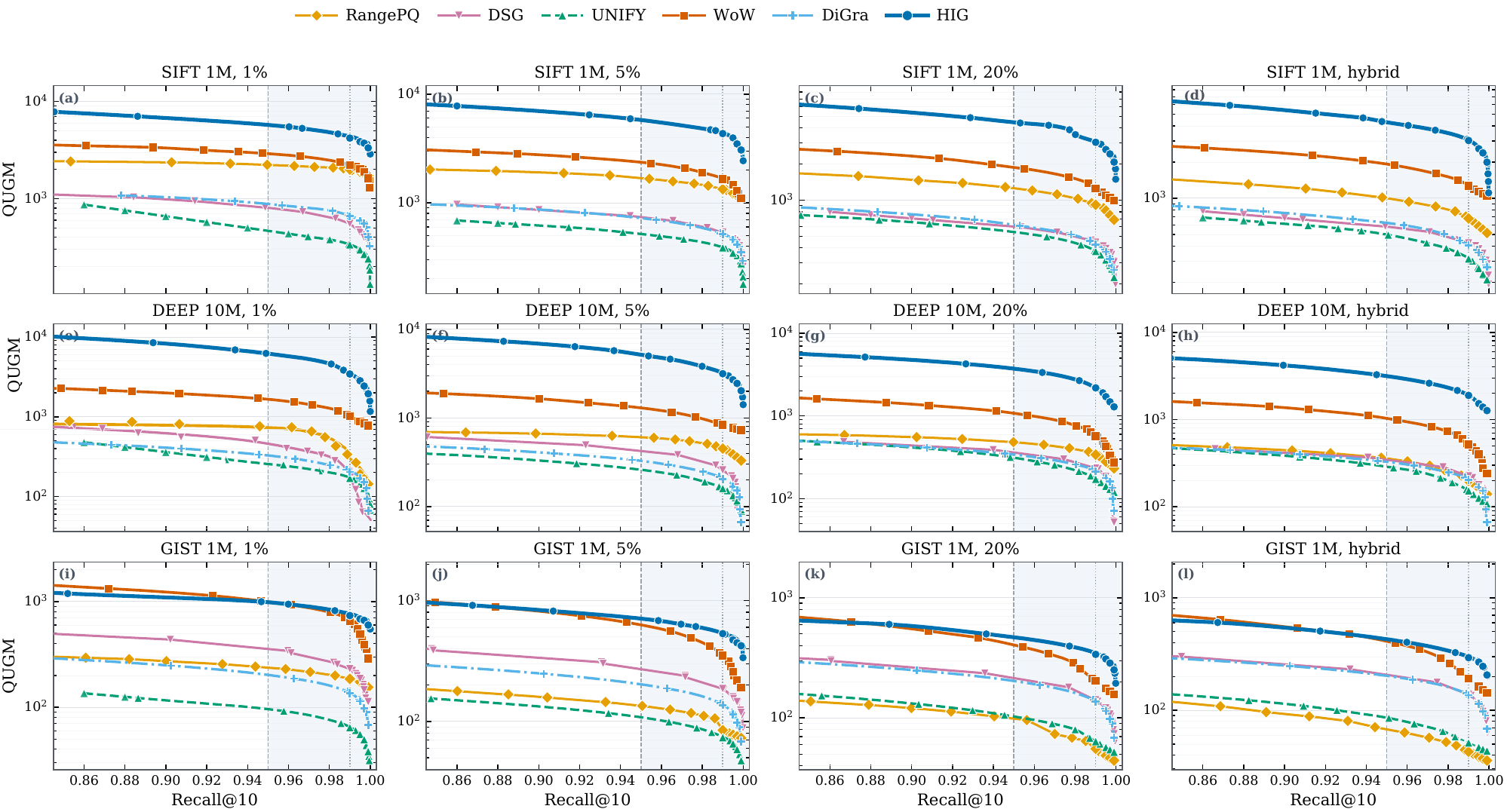}
\caption{Query--update trade-off under matched recall.}
\label{fig:exp1}
\end{figure*}
\paragraph{Workloads}
We evaluate 3 datasets under four scalar-filter selectivity settings: fixed selectivities of $1\%$, $5\%$, $20\%$, and a mixed-selectivity setting in which the target selectivity of each query is sampled uniformly from $[1\%,50\%]$. Uniformly distributed scalar attributes are used as the primary workload. All methods are evaluated under matched query and update workloads.

To ensure fair comparisons while allowing all baselines to keep their indexes up to date, we adopt a batch-wise evaluation protocol following prior work~\cite{dsg}. Specifically, data are inserted in batches, and queries are issued after each insertion batch is completed. This protocol ensures that each method incorporates newly inserted data before processing the subsequent query batch, thereby avoiding update backlogs that could otherwise affect query performance. All methods process queries against indexes that reflect the same insertion progress, enabling a fair comparison of query performance under matched dynamic workloads.

\paragraph{Baselines and parameters.}
We compare HIG with five representative RF-ANN methods:
DSG~\cite{dsg}, UNIFY~\cite{unify}, DiGra~\cite{DiGra},
WoW~\cite{wow}, and RangePQ+~\cite{rangepq}.
All methods use the same dataset splits, range predicates,
and 1,000 queries per measurement point, with $k=10$.
All methods use a single thread for insertion 
and query.  Unless otherwise specified, we follow the parameter configurations
recommended in the original papers or their released implementations.
For dataset-specific settings and implementation-dependent parameters
not directly covered by the original papers, we use the corresponding
configurations in our reproduced implementations.

\begin{itemize}
    \item \textbf{DSG}: We set the graph degree \texttt{M} to 32,
    \texttt{ef\_max}$=500$, and
    \texttt{ef\_con}$=256$.
    The default query parameter is
    \texttt{ef\_search}$=256$, which is varied to obtain
    the QPS--Recall curve.

    \item \textbf{UNIFY}: We set the graph degree \texttt{M} to 16,
    the number of slots to 8, \texttt{al}$=16$, and
    \texttt{ef\_con}$=500$.

    \item \textbf{DiGra}: We set the graph degree \texttt{M} to 16
    for SIFT and 32 for DEEP and GIST, with
    \texttt{ef\_con}$=400$.
    The default \texttt{ef\_search} is 400 and is varied
    to obtain the QPS--Recall curve.

    \item \textbf{WoW}: We set the graph degree \texttt{M} to 16 and use
    \texttt{ef\_con}$=128$ for SIFT and GIST,
    and 256 for DEEP. The window boosting base is set
    to $o=4$. 

    \item \textbf{RangePQ}: We set
    $L_{\rm base}=1000$, \texttt{pq\_ks}$=256$,
    and a chunk size of 10,000, with exact reranking enabled.
\end{itemize}

For each method, we vary its query-time search budget
to construct a QPS--Recall Pareto curve. Comparisons
at matched recall are performed by interpolating QPS
at the corresponding recall levels.

\subsection{Overall Query-Update trade-off}

\begin{figure*}[t]
\centering
\includegraphics[width=0.9\linewidth]{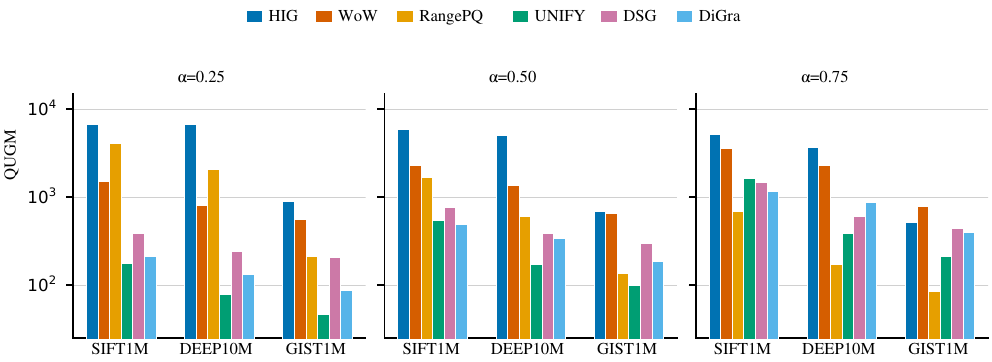}
\caption{Sensitivity of QUGM to different query-update weighting factors ($\alpha$) under matched recall.}
\label{fig:exp2}
\end{figure*}

We evaluate the query--update trade-off of different indexing methods under matched recall constraints. To characterize their joint efficiency, we use QUGM.  Unless otherwise specified, we use $\alpha=0.5$ as the
default weighting setting. A higher QUGM indicates better overall efficiency across query processing and index updates. Figure~\ref{fig:exp1} presents the QUGM--Recall@10 curves across different datasets and filtering selectivities. Figure~\ref{fig:exp2} shows the QUGM curves under different weights between QPS and Update Throughput.
We make the following observations.

(1) HIG achieves superior query--update efficiency across diverse workloads. HIG consistently achieves higher QUGM than competing methods across the four filtering settings across 3 datasets. These results demonstrate that HIG can achieve a favorable balance between query and update efficiency under different retrieval quality requirements. Especially, under matched recall, HIG achieves approximately 2.3$\times$--3.0$\times$ higher QUGM than the strongest competing method across the four filtering settings on SIFT1M. The advantage is even more pronounced on DEEP10M, where HIG delivers approximately 3.0$\times$--4.3$\times$ higher QUGM. 

(2) HIG maintains competitive query--update efficiency across different filter selectivities. We evaluate four filtering settings, including fixed selectivities of 1\%, 5\%, and 20\%, as well as a hybrid workload in which query range widths vary across queries. HIG maintains its strong overall performance across these settings, indicating that its benefits are not restricted to a particular filtering width. In particular, the hybrid workload demonstrates that HIG can accommodate queries with heterogeneous range constraints without requiring a workload-specific index configuration. The results suggest that the combination of hierarchical routing and range-oriented list organization provides a robust solution across different filtering conditions.

(3) HIG retains its query--update advantage under stringent recall requirements. As the target recall increases from 0.95 to 0.99, all methods generally experience a decrease in QUGM due to the additional search effort required to retrieve more accurate results. However, HIG maintains favorable query--update efficiency in the high-recall region on all datasets. This observation is important because it indicates that the improvement is not simply obtained by relaxing retrieval quality. Instead, HIG preserves a favorable balance between query and Update Throughput even under stringent recall requirements.

(4) HIG maintains favorable query--update efficiency under
different weighting preferences. We adopt $\alpha=0.5$ as
the default setting in QUGM, assigning equal importance
to query throughput and update throughput. This choice
is motivated by the inherent trade-off between these two
dimensions in dynamic index design. Improving query
efficiency may require additional index structures and
maintenance operations, increasing update costs;
conversely, reducing update overhead may compromise
query performance. Since these two dimensions are
interdependent and neither should be optimized at the
expense of the other, equal weighting provides a symmetric
and balanced basis for evaluating their joint efficiency.
Importantly, this choice does not assume that queries and
updates have equal arrival rates in real-world workloads.
Rather, it ensures that relative improvements in either
throughput contribute equally to the overall evaluation.

To further investigate whether HIG's advantage depends
on this particular weighting choice, we conduct a
sensitivity analysis using a generalized weighted form:
\begin{equation}
\label{eq:weighted_qugm}
G_{\alpha}
=
\mathrm{QPS}^{\alpha}
\cdot
\mathrm{InsertThroughput}^{1-\alpha},
\end{equation}
where $\alpha$ controls the relative emphasis on query
throughput, while $1-\alpha$ determines the emphasis on
update throughput. The original QUGM corresponds to
$\alpha=0.5$. We additionally evaluate
$\alpha=0.25$ and $\alpha=0.75$, representing
update-oriented and query-oriented evaluation preferences,
respectively.

As shown in Figure~\ref{fig:exp2}, HIG achieves the
highest overall efficiency on all three datasets under
the update-oriented setting ($\alpha=0.25$), demonstrating
its strong insertion capability. More importantly, HIG
maintains a clear advantage under the balanced setting
($\alpha=0.5$), where query throughput and insertion
throughput are assigned equal importance. This result
provides strong evidence that HIG's improvements are
not merely driven by its high update throughput, but
rather stem from its ability to balance query and update
efficiency. Even when query throughput receives greater
weight ($\alpha=0.75$), HIG maintains competitive
query--update efficiency across the evaluated datasets.
Although the relative performance varies with dataset
characteristics and optimization preferences, HIG
demonstrates robust overall efficiency across a broad
range of weighting settings. These results further
validate the effectiveness of HIG as a balanced indexing
solution for dynamic RF-ANN workloads.

\subsection{Index Cost and Resource Footprint}
\begin{figure*}[!t]
\centering
\includegraphics[width=0.9\textwidth]{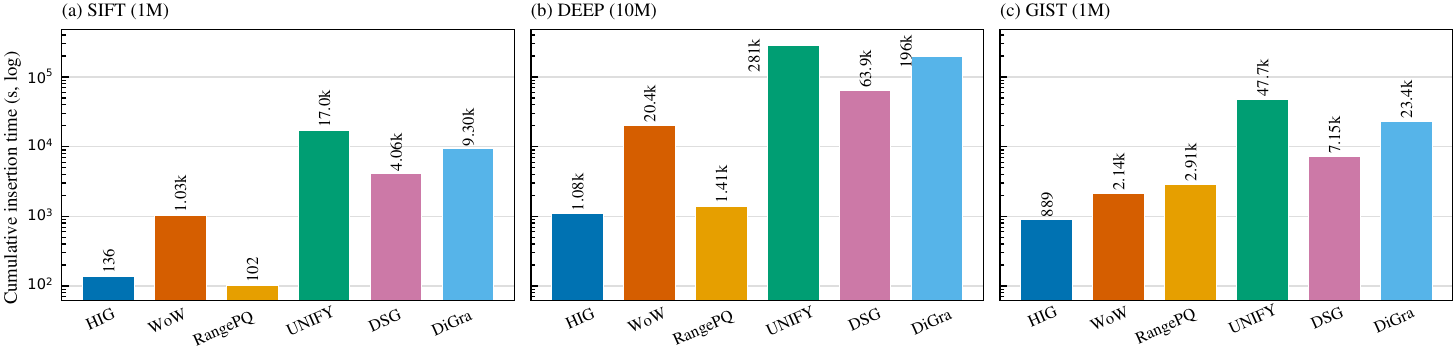}
\caption{Cumulative insertion time comparison across datasets.}
\label{fig:build}
\end{figure*}

\begin{table*}[t]
\centering
\begin{minipage}{\textwidth}
\centering
\caption{Resource footprint of one final shared index per method and dataset.}
\label{tab:footprint}
\footnotesize
\setlength{\tabcolsep}{4.5pt}
\renewcommand{\arraystretch}{1.12}
\begin{tabular*}{\linewidth}{@{\extracolsep{\fill}}lcccccc@{}}
\toprule
\textbf{Method}
& \multicolumn{2}{c}{\textbf{SIFT}}
& \multicolumn{2}{c}{\textbf{DEEP}}
& \multicolumn{2}{c}{\textbf{GIST}} \\
\cmidrule(lr){2-3} \cmidrule(lr){4-5} \cmidrule(lr){6-7}
& \textbf{Mem.} & \textbf{Size}
& \textbf{Mem.} & \textbf{Size}
& \textbf{Mem.} & \textbf{Size} \\
\midrule
HIG
& \underline{1.24} & \underline{0.65}
& \underline{7.80} & \underline{3.85}
& \underline{8.15} & \underline{3.70} \\
RangePQ
& \textbf{0.67} & \textbf{0.08}
& \textbf{5.09} & \textbf{0.75}
& \textbf{4.06} & \textbf{0.28} \\
WoW
& 1.94 & 0.69
& 16.91 & 5.70
& 8.19 & 3.79 \\
DSG
& 5.87 & 3.74
& 47.77 & 42.16
& 10.19 & 5.53 \\
DiGra
& 2.46 & 0.83
& 39.02 & 9.14
& 8.69 & 4.55 \\
UNIFY
& 2.29 & 1.55
& 19.82 & 14.33
& 12.08 & 4.65 \\
\bottomrule
\end{tabular*}

\vspace{0.5ex}
\raggedright
\footnotesize
\emph{Note:} Mem. and Size are reported in GiB. Mem. is the peak
process RSS over training and insertion. Size counts one final query-ready index.
\end{minipage}
\end{table*}
We evaluate indexing cost in terms of cumulative insertion time, peak memory consumption, and final index size. Figure~\ref{fig:build} reports cumulative insertion time under matched recall, while Table~\ref{tab:footprint} summarizes the resource footprint.

(1) As shown in Figure~\ref{fig:build}, HIG achieves competitive query performance with substantially lower insertion cost than graph-oriented methods. Specifically, HIG reduces cumulative insertion time by up to 18.9$\times$, 260.2$\times$, 59.2$\times$, and 181.5$\times$ compared with WoW, UNIFY, DSG, and DiGra, respectively. This advantage stems from its hierarchical centroid-based organization, which avoids expensive vector-level graph construction and maintenance.

(2) Table~\ref{tab:footprint} shows that HIG also maintains a moderate resource footprint. It consistently consumes less peak memory than graph-based methods and achieves index sizes comparable to WoW, while remaining substantially smaller than UNIFY, DSG, and DiGra. Although RangePQ has the smallest footprint, HIG offers a more balanced combination of storage efficiency and query-update performance.

Overall, HIG reduces indexing overhead while preserving competitive query performance, demonstrating a favorable balance between query efficiency, update cost, and resource consumption.

\begin{table*}[t]
\centering
\caption{Cumulative ablation at matched Recall@10 of 0.98 on the 1M SIFT workload. QUGM is computed by Eq.~\eqref{eq:qugm} from the reported QPS and update throughput.}
\label{tab:ablation}
\small
\setlength{\tabcolsep}{8pt}
\renewcommand{\arraystretch}{1.05}
\begin{tabular*}{\textwidth}{@{\extracolsep{\fill}} llrrr}
\toprule
Mode & Components & QPS & Update Throughput & QUGM  \\
\midrule
M0 & Fine-grained IVF
& 3219.1 & 9066.2 & 5402.3 \\

M1 & + Hierarchical IVF
& 5706.7 & 8539.6 & 6980.9  \\

M2 & + Portal Graph and routing redundancy
& 5494.4 & 9152.2 & 7091.3  \\

M3 & + Segment-ordered buffering
& 5782.7 & 8864.4 & 7159.6 \\

M4 & + Incremental maintenance
& \textbf{5822.0} & \textbf{9105.0} & \textbf{7280.7}  \\
\midrule
\multicolumn{2}{l}{M0 $\rightarrow$ M4 improvement}
& +80.9\% & +0.4\% & +34.8\% \\
\bottomrule
\end{tabular*}
\end{table*}
\subsection{Ablation Study}
\label{sec:ablation}

We conduct a cumulative ablation study on 1M SIFT at a matched Recall@10 of 0.98, as reported in Table~\ref{tab:ablation}. Starting from fine-grained IVF (M0), we progressively add hierarchical IVF (M1), Portal and routing redundancy (M2), segment-ordered buffering (M3), and incremental maintenance (M4). Portal is further evaluated in Section~\ref{sec:portal-budget}.

(1) Hierarchical IVF (M1) brings the largest improvement, increasing QPS by 77.3\% while reducing update throughput by only 5.8\%, resulting in a 29.2\% QUGM improvement. This gain comes from coarse-to-fine routing, which narrows the search space and reduces centroid-scanning overhead.

(2) Adding Portal (M2) further improves QUGM by 1.6\%. It achieves 9152.2 ops/s update throughput while keeping QPS within 3.7\% of M1. By introducing only bounded centroid evaluations without affecting insertion, Portal improves routing at low cost, particularly under tight fine-list budgets.

(3) Segment-ordered buffering (M3) improves range filtering through scalar-ordered storage and binary search, avoiding unnecessary scans of non-overlapping records. It increases QPS by 5.2\% with a 3.1\% reduction in update throughput, yielding a further 1.0\% QUGM improvement.

(4) Incremental maintenance (M4) separates insertion from physical reorganization by appending new records to a delta structure and merging them periodically into the ordered main structure. This improves QPS and update throughput by 0.7\% and 2.7\%, respectively, yielding a further 1.7\% QUGM improvement.
\subsection{Portal under Constrained Routing Budgets}
\label{sec:portal-budget}

\begin{figure}[t]
\centering
\includegraphics[width=\linewidth]{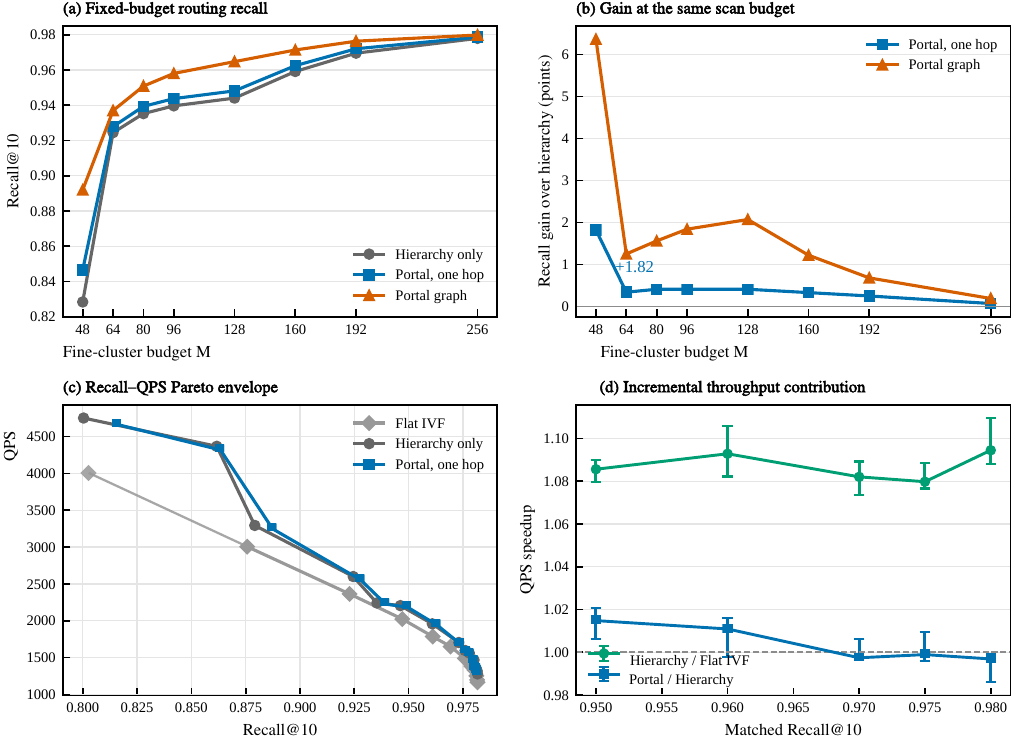}
\caption{Portal graph ablation analysis.}
\label{fig:portal}
\end{figure}

Figure~\ref{fig:portal}(a) and (b) evaluate Portal under a fixed fine-cluster budget $M$: the index, query set, and verification procedure are identical across curves, and only the routing repair changes. Compared with hierarchical routing alone, one-hop Portal improves Recall@10 at every tested budget without increasing the number of selected fine clusters.  The gain is most pronounced under tight budgets, where Recall@10 rises from 0.828 to 0.847 at $M=48$, showing that Portal effectively recovers useful fine clusters lost at coarse boundaries when routing resources are scarce. The multi-hop extension further demonstrates the value of centroid-level connectivity: by walking $G_f$ beyond the first hop, it improves Recall@10 by 6.4 points at $M=48$ and by 1.2 -- 2.1 points for $M=64$--$160$.  HIG adopts the one-hop design by default for its small and predictable routing overhead, and the multi-hop extension offers a direct path to higher recall when needed. In the default configuration, the centroid graph has degree $\kappa=8$, and Portal uses $n_s=8$ source regions and scores at most $B_p=16$ proposals per query (Algorithm~\ref{alg:hig-search}).
\subsection{Parameter Study}
\begin{figure}[t]
\centering
\includegraphics[width=\linewidth]{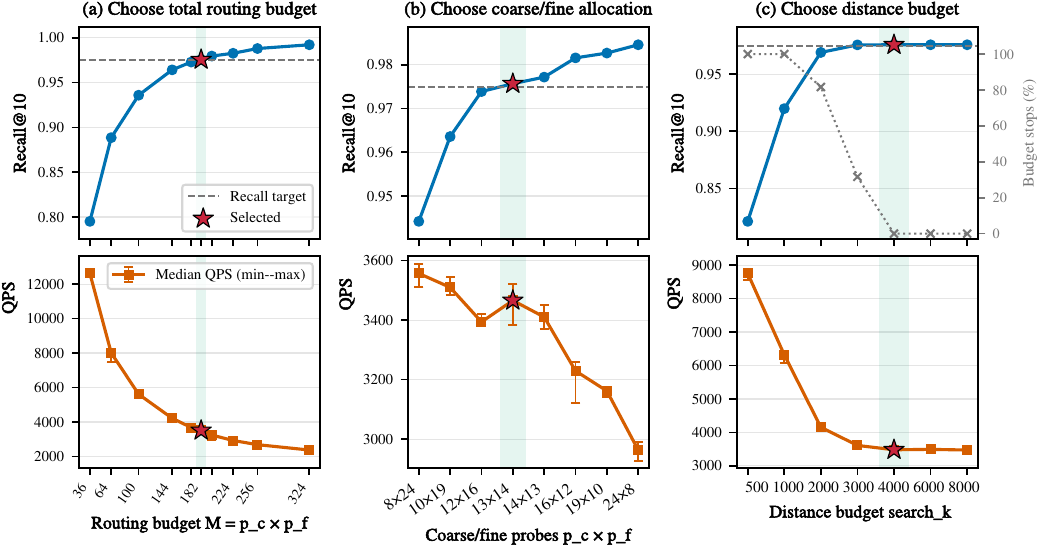}
\caption{Probe-budget sensitivity.}
\label{fig:para}
\end{figure}

We study the sensitivity of HIG to three query-time parameters: the total routing budget, coarse/fine probing allocation, and distance computation budget, as shown in Figure~\ref{fig:para}. Following the standard IVF cost model, the number of fine lists balances centroid-routing and candidate-scanning costs, with $\sqrt{N}$ being a common guideline~\cite{faiss_guidelines}.

(1) Figure~\ref{fig:para}(a) evaluates the total routing budget $M=n_cn_f$, where $n_c$ and $n_f$ control coarse- and fine-level probing, respectively. Increasing $M$ improves recall but incurs higher routing overhead and lower QPS. Beyond a recall of approximately 0.975, additional probing yields diminishing gains. We therefore select the budget near this point.

(2) Figure~\ref{fig:para}(b) examines different coarse/fine probing allocations under comparable routing budgets. The configuration $(n_c,n_f)=(13,14)$ achieves approximately 0.976 recall with a median QPS of around 3,500, providing a favorable balance between routing coverage and query efficiency.

(3) Figure~\ref{fig:para}(c) evaluates the distance computation budget $\texttt{search\_k}$. Recall improves with larger budgets but gradually saturates, approaching 0.975 at $\texttt{search\_k}=4000$. Further increases bring negligible gains, so we adopt 4000 as the default setting.

Accordingly, we set the numbers of coarse and fine centroids to 4096 and 64, respectively, during index construction. At query time, we use $(n_c,n_f)=(13,14)$ and $\texttt{search\_k}=4000$ as the default configuration.

\section{Conclusion}
\label{sec:conclusion}
In this paper, we focus on the performance trade-off between query efficiency and update efficiency in dynamic RF-ANN search. We argue that evaluating dynamic hybrid indexes solely by query throughput provides an incomplete picture, as index maintenance and incremental insertions can impose substantial costs on continuously evolving workloads. To address this issue, we introduce a complementary evaluation perspective that jointly considers query throughput and update throughput, using their geometric mean (QUGM) as an aggregate measure of query-update performance.

Following this perspective, we propose HIG, a hierarchical IVF index designed to balance query performance and dynamic update efficiency. HIG integrates two-level IVF partitioning with centroid-level graph-guided routing refinement. By leveraging connectivity among fine-cluster centroids, Portal repairs routing errors across partition boundaries and improves cluster selection quality without increasing the downstream fine-list scanning budget. Meanwhile, its segment-ordered insertion-friendly layout separates direct insertion from deferred reorganization, enabling efficient range-restricted candidate verification while avoiding the need to maintain a globally ordered structure on every insertion. Together with lightweight centroid-level routing metadata and lazy deletion, HIG avoids expensive foreground maintenance of vector-level graph structures and supports dynamic insertions and deletions.

Our evaluation demonstrates that HIG achieves a competitive balance between query and update performance across different datasets and filter selectivities. Although HIG does not always achieve the highest query throughput or the smallest memory footprint, it consistently offers a favorable overall trade-off across recall, query throughput, update throughput, build cost, and index size. In particular, its hierarchical organization and insertion-friendly data layout reduce the maintenance overhead associated with dynamic workloads, while centroid-level routing refinement helps preserve search effectiveness under constrained scanning budgets. These results highlight the importance of considering query and update efficiency jointly when designing and evaluating dynamic hybrid indexes.

The current design focuses on single-attribute range predicates in a single-machine setting. Extending HIG to support multi-attribute and categorical predicates, access-control constraints, billion-scale datasets, and distributed deployments remains an important direction for future work. These extensions will require richer predicate summaries, more flexible routing and query planning, and scalable data organization and maintenance mechanisms.

\bibliographystyle{IEEEtran}
\bibliography{references}

@article{hnsw,
  author = {Malkov, Yury A. and Yashunin, Dmitry A.},
  title = {Efficient and Robust Approximate Nearest Neighbor Search Using Hierarchical Navigable Small World Graphs},
  journal = {IEEE Transactions on Pattern Analysis and Machine Intelligence},
  volume = {42},
  number = {4},
  pages = {824--836},
  year = {2020},
  doi = {10.1109/TPAMI.2018.2889473}
}

@article{faiss,
  author = {Matthijs Douze and Alexandr Guzhva and Chengqi Deng and Jeff Johnson and Gergely Szilvasy and Pierre-Emmanuel Mazar{\'e} and Maria Lomeli and Lucas Hosseini and Herv{\'e} J{\'e}gou},
  title = {The {Faiss} library},
  journal = {arXiv preprint arXiv:2401.08281},
  year = {2024},
  doi = {10.48550/arXiv.2401.08281}
}

@inproceedings{filtereddiskann,
  author = {Siddharth Gollapudi and Neel Karia and Varun Sivashankar and Ravishankar Krishnaswamy and Nikit Begwani and Swapnil Raz and Yiyong Lin and Yin Zhang and Neelam Mahapatro and Premkumar Srinivasan and Amit Singh and Harsha Vardhan Simhadri},
  title = {{Filtered-DiskANN}: Graph Algorithms for Approximate Nearest Neighbor Search with Filters},
  booktitle = {Proceedings of the ACM Web Conference 2023},
  pages = {3406--3416},
  publisher = {ACM},
  year = {2023},
  doi = {10.1145/3543507.3583552}
}

@article{nsg,
  author = {Cong Fu and Chao Xiang and Changxu Wang and Deng Cai},
  title = {Fast Approximate Nearest Neighbor Search With The Navigating Spreading-out Graph},
  journal = {Proceedings of the VLDB Endowment},
  volume = {12},
  number = {5},
  pages = {461--474},
  year = {2019},
  doi = {10.14778/3303753.3303754}
}

@inproceedings{scann,
  author = {Guo, Ruiqi and Sun, Philip and Lindgren, Erik and Geng, Quan and Simcha, David and Chern, Felix and Kumar, Sanjiv},
  title = {Accelerating Large-Scale Inference with Anisotropic Vector Quantization},
  booktitle = {Proceedings of the 37th International Conference on Machine Learning},
  series = {Proceedings of Machine Learning Research},
  volume = {119},
  pages = {3887--3896},
  publisher = {PMLR},
  year = {2020}
}

@article{freshdiskann,
  author = {Aditi Singh and Suhas Jayaram Subramanya and Ravishankar Krishnaswamy and Harsha Vardhan Simhadri},
  title = {{FreshDiskANN}: A Fast and Accurate Graph-Based {ANN} Index for Streaming Similarity Search},
  journal = {arXiv preprint arXiv:2105.09613},
  year = {2021},
  doi = {10.48550/arXiv.2105.09613}
}

@inproceedings{milvus,
  author = {Jianguo Wang and Xiaomeng Yi and Rentong Guo and Hai Jin and Peng Xu and Shengjun Li and Xiangyu Wang and Xiangzhou Guo and Chengming Li and Xiaohai Xu and Kun Yu and Yuxing Yuan and Yinghao Zou and Jiquan Long and Yudong Cai and Zhenxiang Li and Zhifeng Zhang and Yihua Mo and Jun Gu and Ruiyi Jiang and Yi Wei and Charles Xie},
  title = {{Milvus}: A Purpose-Built Vector Data Management System},
  booktitle = {Proceedings of the 2021 International Conference on Management of Data},
  pages = {2614--2627},
  publisher = {ACM},
  year = {2021},
  doi = {10.1145/3448016.3457550}
}

@article{acorn,
  author = {Patel, Liana and Kraft, Peter and Guestrin, Carlos and Zaharia, Matei},
  title = {{ACORN}: Performant and Predicate-Agnostic Search Over Vector Embeddings and Structured Data},
  journal = {Proceedings of the ACM on Management of Data},
  volume = {2},
  number = {3},
  articleno = {120},
  numpages = {27},
  pages = {120:1--120:27},
  year = {2024},
  doi = {10.1145/3654923}
}

@article{serf,
  author = {Zuo, Chaoji and Qiao, Miao and Zhou, Wenchao and Li, Feifei and Deng, Dong},
  title = {{SeRF}: Segment Graph for Range-Filtering Approximate Nearest Neighbor Search},
  journal = {Proceedings of the ACM on Management of Data},
  volume = {2},
  number = {1},
  articleno = {69},
  numpages = {26},
  pages = {69:1--69:26},
  year = {2024},
  doi = {10.1145/3639324}
}

@inproceedings{winfilter,
  author = {Engels, Joshua and Landrum, Ben and Yu, Shangdi and Dhulipala, Laxman and Shun, Julian},
  title = {Approximate Nearest Neighbor Search with Window Filters},
  booktitle = {Proceedings of the 41st International Conference on Machine Learning},
  series = {Proceedings of Machine Learning Research},
  volume = {235},
  pages = {12469--12490},
  publisher = {PMLR},
  year = {2024}
}

@article{irange,
  author = {Xu, Yuexuan and Gao, Jianyang and Gou, Yutong and Long, Cheng and Jensen, Christian S.},
  title = {{iRangeGraph}: Improvising Range-dedicated Graphs for Range-filtering Nearest Neighbor Search},
  journal = {Proceedings of the ACM on Management of Data},
  volume = {2},
  number = {6},
  articleno = {239},
  numpages = {26},
  pages = {239:1--239:26},
  year = {2024},
  doi = {10.1145/3698814}
}

@article{dsg,
  author = {Peng, Zhencan and Qiao, Miao and Zhou, Wenchao and Li, Feifei and Deng, Dong},
  title = {Dynamic Range-Filtering Approximate Nearest Neighbor Search},
  journal = {Proceedings of the VLDB Endowment},
  volume = {18},
  number = {10},
  pages = {3256--3268},
  year = {2025},
  doi = {10.14778/3748191.3748193}
}

@article{unify,
  author = {Liang, Anqi and Zhang, Pengcheng and Yao, Bin and Chen, Zhongpu and Song, Yitong and Cheng, Guangxu},
  title = {{UNIFY}: Unified Index for Range Filtered Approximate Nearest Neighbors Search},
  journal = {Proceedings of the VLDB Endowment},
  volume = {18},
  number = {4},
  pages = {1118--1130},
  year = {2024},
  doi = {10.14778/3717755.3717770}
}

@misc{puck,
  author = {{Baidu}},
  title = {{Puck}: A High-Performance {ANN} Search Engine},
  year = {{n.d.}},
  howpublished = {\url{https://github.com/baidu/puck}},
  note = {Accessed December 22, 2026}
}

@inproceedings{caps,
  author = {Gaurav Gupta and Jonah Wonkyu Yi and Benjamin Coleman and Vihan Lakshman and Chen Luo and Anshumali Shrivastava},
  title = {{CAPS}: A Practical Partition Index for Filtered Similarity Search},
  booktitle = {Proceedings of the 3rd International Workshop on Interactive and Scalable Information Retrieval Methods for E-Commerce (ISIR-eCom)},
  year = {2024}
}

@inproceedings{spann,
  author = {Qi Chen and Bing Zhao and Haidong Wang and Mingqin Li and Chuanjie Liu and Zengzhong Li and Mao Yang and Jingdong Wang},
  title = {{SPANN}: Highly-efficient Billion-scale Approximate Nearest Neighbor Search},
  booktitle = {Advances in Neural Information Processing Systems},
  volume = {34},
  pages = {5199--5212},
  publisher = {Curran Associates, Inc.},
  year = {2021}
}

@inproceedings{spfresh,
  author = {Yuming Xu and Hengyu Liang and Jin Li and Shuotao Xu and Qi Chen and Qianxi Zhang and Cheng Li and Ziyue Yang and Fan Yang and Yuqing Yang and Peng Cheng and Mao Yang},
  title = {{SPFresh}: Incremental In-Place Update for Billion-Scale Vector Search},
  booktitle = {Proceedings of the 29th Symposium on Operating Systems Principles},
  pages = {545--561},
  publisher = {ACM},
  year = {2023},
  doi = {10.1145/3600006.3613166}
}

@inproceedings{ubis,
  author = {Yuhui Lai and Shixun Huang and Sheng Wang},
  title = {Updatable Balanced Index for Stable Streaming Similarity Search over Large-Scale Fresh Vectors},
  booktitle = {2025 IEEE International Conference on Big Data (BigData)},
  pages = {540--549},
  publisher = {IEEE},
  year = {2025},
  doi = {10.1109/BigData66926.2025.11401701}
}

@article{adaptiveivf,
  author = {Jason Mohoney and Anil Pacaci and Shihabur Rahman Chowdhury and Umar Farooq Minhas and Jeffery Pound and Cedric Renggli and Nima Reyhani and Ihab F. Ilyas and Theodoros Rekatsinas and Shivaram Venkataraman},
  title = {Incremental {IVF} Index Maintenance for Streaming Vector Search},
  journal = {arXiv preprint arXiv:2411.00970},
  year = {2024},
  doi = {10.48550/arXiv.2411.00970}
}

@article{rairs,
  author = {Zehai Yang and Shimin Chen},
  title = {{RAIRS}: Optimizing Redundant Assignment and List Layout for {IVF}-Based {ANN} Search},
  journal = {Proceedings of the ACM on Management of Data},
  volume = {4},
  number = {1},
  articleno = {73},
  numpages = {27},
  pages = {73:1--73:27},
  year = {2026},
  doi = {10.1145/3786687}
}

@inproceedings{babenko2016efficient,
  author = {Babenko, Artem and Lempitsky, Victor},
  title = {Efficient Indexing of Billion-Scale Datasets of Deep Descriptors},
  booktitle = {Proceedings of the IEEE Conference on Computer Vision and Pattern Recognition},
  pages = {2055--2063},
  publisher = {IEEE},
  year = {2016},
  doi = {10.1109/CVPR.2016.226}
}

@article{DiGra,
  author = {Jiang, Mengxu and Yang, Zhi and Zhang, Fangyuan and Hou, Guanhao and Shi, Jieming and Zhou, Wenchao and Li, Feifei and Wang, Sibo},
  title = {{DIGRA}: A Dynamic Graph Indexing for Approximate Nearest Neighbor Search with Range Filter},
  journal = {Proceedings of the ACM on Management of Data},
  volume = {3},
  number = {3},
  articleno = {148},
  numpages = {26},
  pages = {148:1--148:26},
  publisher = {Association for Computing Machinery},
  year = {2025},
  doi = {10.1145/3725399}
}

@article{wow,
  author = {Ziqi Wang and Jingzhe Zhang and Wei Hu},
  title = {{WoW}: A Window-to-Window Incremental Index for Range-Filtering Approximate Nearest Neighbor Search},
  journal = {Proceedings of the ACM on Management of Data},
  volume = {3},
  number = {6},
  articleno = {378},
  numpages = {27},
  pages = {378:1--378:27},
  year = {2025},
  doi = {10.1145/3769843}
}

@article{rangepq,
  author = {Zhang, Fangyuan and Jiang, Mengxu and Hou, Guanhao and Shi, Jieming and Fan, Hua and Zhou, Wenchao and Li, Feifei and Wang, Sibo},
  title = {Efficient Dynamic Indexing for Range Filtered Approximate Nearest Neighbor Search},
  journal = {Proceedings of the ACM on Management of Data},
  volume = {3},
  number = {3},
  articleno = {152},
  numpages = {26},
  pages = {152:1--152:26},
  year = {2025},
  doi = {10.1145/3725401}
}

@article{clip,
  author = {Song, Yitong and Lu, Shuhang and Zhou, Xuanhe and Zhang, Pengcheng and Xu, Jianliang},
  title = {{CLIP}: Lightweight Cosine-Law-Based Inverted-List Pruning for {IVF}-Based Vector Search},
  journal = {arXiv preprint arXiv:2606.29968},
  year = {2026},
  doi = {10.48550/arXiv.2606.29968}
}

@misc{faiss_guidelines,
  author = {{Faiss contributors}},
  title = {Guidelines to Choose an Index},
  year = {{n.d.}},
  howpublished = {\url{https://github.com/facebookresearch/faiss/wiki/Guidelines-to-choose-an-index}},
  note = {Accessed December 22, 2026}
}

@article{stable,
  author = {Yang, Qianyun and Chen, Zhiwei and Hu, Yupeng and Li, Zixu and Fu, Zhiheng and Nie, Liqiang},
  title = {{STABLE}: Efficient Hybrid Nearest Neighbor Search via Magnitude-Uniformity and Cardinality-Robustness},
  journal = {IEEE Transactions on Knowledge and Data Engineering},
  volume = {38},
  number = {6},
  pages = {3927--3944},
  year = {2026},
  doi = {10.1109/TKDE.2026.3676465}
}

@article{pq,
  author = {J{\'e}gou, Herv{\'e} and Douze, Matthijs and Schmid, Cordelia},
  title = {Product Quantization for Nearest Neighbor Search},
  journal = {IEEE Transactions on Pattern Analysis and Machine Intelligence},
  volume = {33},
  number = {1},
  pages = {117--128},
  year = {2011},
  doi = {10.1109/TPAMI.2010.57}
}

@inproceedings{imi,
  author = {Babenko, Artem and Lempitsky, Victor},
  title = {The Inverted Multi-Index},
  booktitle = {Proceedings of the IEEE Conference on Computer Vision and Pattern Recognition},
  pages = {3069--3076},
  publisher = {IEEE},
  year = {2012},
  doi = {10.1109/CVPR.2012.6248038}
}

@inproceedings{opq,
  author = {Ge, Tiezheng and He, Kaiming and Ke, Qifa and Sun, Jian},
  title = {Optimized Product Quantization for Approximate Nearest Neighbor Search},
  booktitle = {Proceedings of the IEEE Conference on Computer Vision and Pattern Recognition},
  pages = {2946--2953},
  publisher = {IEEE},
  year = {2013},
  doi = {10.1109/CVPR.2013.379}
}

@inproceedings{polysemous,
  author = {Douze, Matthijs and J{\'e}gou, Herv{\'e} and Perronnin, Florent},
  title = {Polysemous Codes},
  booktitle = {Computer Vision -- ECCV 2016},
  pages = {785--801},
  publisher = {Springer},
  year = {2016},
  doi = {10.1007/978-3-319-46475-6_48}
}

@article{faissgpu,
  author = {Johnson, Jeff and Douze, Matthijs and J{\'e}gou, Herv{\'e}},
  title = {Billion-Scale Similarity Search with {GPUs}},
  journal = {IEEE Transactions on Big Data},
  volume = {7},
  number = {3},
  pages = {535--547},
  year = {2021},
  doi = {10.1109/TBDATA.2019.2921572}
}

@article{zhang2024hybench,
  author = {Chao Zhang and Guoliang Li and Tao Lv},
  title = {{HyBench}: A New Benchmark for {HTAP} Databases},
  journal = {Proceedings of the VLDB Endowment},
  volume = {17},
  number = {5},
  pages = {939--951},
  year = {2024},
  doi = {10.14778/3641204.3641206}
}

@inproceedings{sir,
  author = {Stanley, Theban and Vanjara, Nihar and Pan, Yanxin and Pirogova, Ekaterina and Chakraborty, Swagata and Chaudhuri, Abon},
  title = {{SIR}: Similar Image Retrieval for Product Search in E-Commerce},
  booktitle = {Similarity Search and Applications},
  series = {Lecture Notes in Computer Science},
  volume = {12440},
  pages = {338--351},
  publisher = {Springer},
  year = {2020},
  doi = {10.1007/978-3-030-60936-8_26}
}

@inproceedings{street2shop,
  author = {Kiapour, M. Hadi and Han, Xufeng and Lazebnik, Svetlana and Berg, Alexander C. and Berg, Tamara L.},
  title = {Where to Buy It: Matching Street Clothing Photos in Online Shops},
  booktitle = {Proceedings of the IEEE International Conference on Computer Vision},
  pages = {3343--3351},
  publisher = {IEEE},
  year = {2015},
  doi = {10.1109/ICCV.2015.382}
}

@article{realtimesocial,
  author = {Gao, Lianli and Wang, Yuan and Li, Dongsheng and Shao, Junming and Song, Jingkuan},
  title = {Real-Time Social Media Retrieval with Spatial, Temporal and Social Constraints},
  journal = {Neurocomputing},
  volume = {253},
  pages = {77--88},
  year = {2017},
  doi = {10.1016/j.neucom.2016.11.078}
}

@inproceedings{streamingrag,
  author = {Sankaradas, Murugan and Rajendran, Ravi K. and Chakradhar, Srimat T.},
  title = {{StreamingRAG}: Real-time Contextual Retrieval and Generation Framework},
  booktitle = {Proceedings of the 2024 Workshop on AI for Systems},
  pages = {1--6},
  year = {2024}
}

@article{ivfadc,
  author = {J{\'e}gou, Herv{\'e} and Douze, Matthijs and Schmid, Cordelia},
  title = {Product Quantization for Nearest Neighbor Search},
  journal = {IEEE Transactions on Pattern Analysis and Machine Intelligence},
  volume = {33},
  number = {1},
  pages = {117--128},
  year = {2011},
  doi = {10.1109/TPAMI.2010.57}
}

@article{jegou2011product,
  author = {J{\'e}gou, Herv{\'e} and Douze, Matthijs and Schmid, Cordelia},
  title = {Product Quantization for Nearest Neighbor Search},
  journal = {IEEE Transactions on Pattern Analysis and Machine Intelligence},
  volume = {33},
  number = {1},
  pages = {117--128},
  year = {2011},
  doi = {10.1109/TPAMI.2010.57}
}

@inproceedings{pmlr-v235-engels24a,
  author = {Engels, Joshua and Landrum, Ben and Yu, Shangdi and Dhulipala, Laxman and Shun, Julian},
  title = {Approximate Nearest Neighbor Search with Window Filters},
  booktitle = {Proceedings of the 41st International Conference on Machine Learning},
  series = {Proceedings of Machine Learning Research},
  volume = {235},
  pages = {12469--12490},
  publisher = {PMLR},
  year = {2024}
}

@inproceedings{realtimevisualsearch,
  author = {Jie Li and Haifeng Liu and Chuanghua Gui and Jianyu Chen and Zhenyuan Ni and Ning Wang and Yuan Chen},
  title = {The Design and Implementation of a Real Time Visual Search System on {JD} E-commerce Platform},
  booktitle = {Proceedings of the 19th International Middleware Conference Industry},
  pages = {9--16},
  publisher = {ACM},
  year = {2018},
  doi = {10.1145/3284028.3284030}
}

@article{gaussdbvector,
  author = {Ji Sun and Guoliang Li and James Pan and Jiang Wang and Yongqing Xie and Ruicheng Liu and Wen Nie},
  title = {{GaussDB-Vector}: A Large-Scale Persistent Real-Time Vector Database for {LLM} Applications},
  journal = {Proceedings of the VLDB Endowment},
  volume = {18},
  number = {12},
  pages = {4951--4963},
  year = {2025},
  doi = {10.14778/3750601.3750619}
}
\end{document}